\documentclass[aps,prd,a4paper,superscriptaddress,nofootinbib,twocolumn,letter]{revtex4-1}
\usepackage{ulem}
\usepackage{color}
\usepackage{graphicx}
\usepackage{hyperref}   
\usepackage{appendix}
\usepackage{epsfig}
\usepackage{epstopdf}
\usepackage{amsmath}
\usepackage{subfig}
\usepackage{comment}
\usepackage{bm}
\usepackage{slashed}
\usepackage[dvipsnames]{xcolor}
\hypersetup{colorlinks=true,linkcolor=blue,citecolor=magenta,urlcolor=blue,filecolor=blue}

\begin{document}

\title{ Revisiting finite-size effects on heavy quarkonium dissociation}
\author{Yu-Xin Xiao}
\affiliation{Key Laboratory of Information Functional Material for Fujian Higher Education, Quanzhou Normal University, Quanzhou 362000, China}
\author{He-Xia Zhang}
\email{Corresponding author: hxzhang@qztc.edu.cn}
\affiliation{Key Laboratory of Information Functional Material for Fujian Higher Education, Quanzhou Normal University, Quanzhou 362000, China}

\begin{abstract}
We revisit finite-size effects on heavy quarkonium dissociation in the quark-gluon plasma by focusing on the medium response rather than imposing spatial confinement on quarkonium states.
Finite-size effects are incorporated through  an infrared momentum cutoff in the thermal loop integrals of the hard-thermal-loop gluon self-energies within the real-time formalism. The resulting resummed gluon propagators and dielectric permittivity are used to construct a size-dependent complex heavy-quark potential, incorporating both perturbative Coulombic and nonperturbative string contributions.
We find that  both the Debye screening and Landau damping mass scales decrease as the system size decreases, with the former exhibiting a stronger suppression. These finite-size modifications shift the real part of the potential upward and enhance the magnitude of its imaginary part. By solving the Schr\"odinger equation with the full complex potential, we extract the binding energies and thermal widths of $J/\psi$ and $\Upsilon(1S)$ from their complex eigenenergies. Both quantities increase as the system size decreases, but the binding energies exhibit a more pronounced increase. Consequently, the dissociation temperatures increase as the system size decreases, indicating enhanced thermal stability of heavy quarkonia in smaller systems. 
This trend  is opposite to that reported in a previous study  
employing hard-wall confinement,
highlighting the need for a more comprehensive understanding of finite-size effects on quarkonium dissociation.
 \end{abstract}

\maketitle

\section{Introduction}\label{sec:1}

Quantum chromodynamics (QCD) predicts a phase transition from hadrons to quark-gluon plasma (QGP) at high temperatures and/or densities.
Heavy quarkonia provide valuable probes of the QGP produced in relativistic heavy-ion collisions (HICs). 
The properties of heavy quarkonia can be studied by solving the nonrelativistic Schr\"odinger equation with a heavy-quark potential~\cite{Margotta:2011complex}. In vacuum, the interaction between a heavy quark and antiquark is well described by the Cornell potential, which combines a short-distance Coulombic term and a long-distance linear confining term~\cite{Eichten:1974af,Eichten:1978tg}.
At zero temperature, the interaction  between a heavy quark and an antiquark is well  described by the Cornell potential, which combines a short-distance Coulombic term with a long-distance linear confining term~\cite{Eichten:1974af,Eichten:1978tg}. 
At finite temperature, color screening in the QGP weakens the heavy-quark interaction and reduces quarkonium binding energies~\cite{Karsch:1988rj,Karsch:1987pv}. The suppression of $J/\psi$ production, originally proposed by Matsui and Satz as a signature of QGP formation~\cite{Matsui:1986dk}, has been observed in heavy-ion collision experiments~\cite{NA50:1999stx,PHENIX:2006gsi,ALICE:2013osk}. In addition to color screening, the in-medium heavy-quark potential develops an imaginary part arising from Landau damping and thermally induced singlet-to-octet transitions~\cite{Grandchamp:2001pf,Laine:2006ns,Brambilla:2008static,Brambilla:2011sg}. 
This imaginary part gives rise to thermal widths of heavy quarkonia and triggers quarkonium dissociation.

The QGP  produced in  HICs  at the Relativistic Heavy Ion Collider
(RHIC) and the Large Hadron Collider (LHC) has  a finite size, typically ranging from 2 fm  to 10 fm~\cite{Palhares:2009tf,STAR:2005gfr}, depending on the size of the colliding nuclei, the center-of-mass energy, and the collision centrality~\cite{dEnterria:2020dwq,Shou:2024uga,Tomasik:2002rx}.
Current experimental efforts increasingly focus on QGP studies in smaller collision systems~\cite{Grosse-Oetringhaus:2024bwr,Lacey:2025bos,Singh:2021evv,Krizek:2024gbc,ALICE:2026zck,ATLAS:2026fos}. Therefore, understanding finite-size effects is important for studying the strongly interacting matter produced in HICs.
There is a wealth of literature exploring the finite-size effects on the thermodynamic and transport properties of the strongly interacting matter~\cite{Pal:2023aai,Chahal:2023khc,Bhattacharyya:2012rp,Singh:2025nri,Sarkar:2017bqy,Saha:2017xjq}.
Lattice QCD and effective model studies have also examined their influence on the chiral phase transition and the location of the QCD critical endpoint~\cite{Palhares:2009tf,Bhattacharyya:2014uxa,Klein:2017shl,Kovacs:2023kbv,Kovacs:2025gct,Borsanyi:2025lim,Tripolt:2013zfa,Braun:2011iz,Zhao:2018nqa,Xu:2019gia}. 
Meanwhile, medium modifications of the heavy-quark potential have been studied under various conditions including  bulk viscosity~\cite{Du:2016wdx,Thakur:2020ifi},  momentum anisotropy~\cite{Dumitru:2009fy,Dumitru:2007hy,Debnath:2025cmd}, nonextensive effects~\cite{Zhang:2026occ,Xiao:2025cal}, and magnetic fields~\cite{Zhang:2023ked,Ghosh:2022sxi,Nilima:2026udw}. However,  the finite-size dependence of the medium response entering the heavy-quark potential remains largely unexplored.  This motivates us to investigate how finite-size effects modify the in-medium heavy-quark potential and, consequently, quarkonium dissociation.

Finite-size effects on heavy quarkonium dissociation have also been investigated. In Ref.~\cite{Cheng:2019xlx}, the binding energies and dissociation temperatures of  quarkonium  states were studied in an impenetrable spherical cavity by imposing hard-wall boundary conditions on the two-body wave function, using a real effective potential~\cite{Digal:2005ht}. In this approach, finite-size effects arise from geometric confinement, while the underlying in-medium potential remains independent of the system size. 
 In Ref.~\cite{Guo:2018qxg}, finite-size effects on the gluon-dissociation rates of heavy quarkonia were investigated in a longitudinally finite medium by discretizing the longitudinal momenta of thermal gluons. This approach was further extended in Ref.~\cite{Wang:2024xeo} to study $J/\psi$ gluon dissociation under entropy conservation, accounting for finite-size modifications of the medium thermodynamics and temperature evolution.

In this work, we revisit the finite-size effects on heavy quarkonium dissociation  by focusing on modifications of  the QGP medium response rather than imposing explicit spatial boundary conditions on quarkonium states, as in Ref.~\cite{Cheng:2019xlx}. 
We introduce an infrared momentum cutoff in the thermal loop integrals of the hard-thermal-loop (HTL) gluon self-energies, following the prescription adopted in previous finite-volume studies~\cite{Bhattacharyya:2015zka,Pal:2023aai}. .The modified self-energies enter the resummed gluon propagators, affecting both Debye screening and Landau damping. 
Based on the finite-size-modified propagators, we obtain the dielectric permittivity and construct a size-dependent complex heavy-quark potential. We then solve the Schr\"odinger equation with this potential to obtain the complex eigenenergies and wave functions of $J/\psi$ and $\Upsilon(1S)$, from which we determine the binding energies and thermal widths. Finally, we estimate the dissociation temperatures  of $J/\psi$ and $\Upsilon(1S)$,at different system sizes.

The paper is organized as follows. In Sec.~\ref{sec:2}, we calculate the finite-size-modified HTL gluon self-energies within the real-time formalism, obtain the Debye screening and Landau damping masses, and derive the corresponding resummed gluon propagators. In Sec.~\ref{sec:3}, we derive the dielectric permittivity and construct the complex heavy-quark potential, examining the finite-size dependence of its real and imaginary parts. In Sec.~\ref{sec:4}, we describe the numerical solution of the Schr"odinger equation and present the radial probability densities, binding energies, thermal widths, and dissociation temperatures of heavy quarkonia for different system sizes. Finally, Sec.~\ref{sec:5} summarizes our findings and provides an outlook.

\section{Finite-size effects on the thermal response of the QGP}\label{sec:2}
In vacuum, the short-distance interaction between a heavy quark and antiquark is dominated by one-gluon exchange, giving rise to the Coulombic term of the Cornell potential~\cite{Eichten:1978tg}. 
At finite temperature, interactions with thermal partons in the QGP modify the propagation of the exchanged gluon. 
 Within the HTL framework, these medium effects are encoded in the gluon self-energies, giving rise to Debye screening and Landau damping~\cite{Kapusta:1989tk,Bellac:2011kqa}.
 Both effects modify the heavy quark potential
 and consequently influence quarkonium dissociation. Therefore, to investigate the finite-size effects on quarkonium dissociation, we begin by examining the size dependence of the HTL gluon self-energies.

We calculate the finite-temperature gluon self-energies and resummed gluon propagators in the real-time formalism of thermal field theory.
In the Keldysh representation, the  retarded (R), advanced (A) and symmetric (S) components of the bare quark propagators are expressed as~\cite{Kapusta:1989tk,Bellac:2011kqa} 
\begin{align}
D_{R/A}(K)&=
 \frac{  \displaystyle{\not} K}{K^2\pm i\,\mathrm{sgn}(k_0)\epsilon}\label{eq:SRA},\\
    D_{S}(K)&=
   - 2\pi i  \displaystyle{\not} K
   [1-2N(k_0)]\delta(K^2), \label{eq:SF} 
\end{align}
where $N(k_0)=\Theta(k_0)f_{F}^{+}(k_0)+\Theta(-k_0)f_{F}^{-}(-k_0)$ with  $\Theta(x)$ being the Heaviside step function.  $f^{\pm }_{F}$  denote the distribution function of (anti-)quarks, which in thermal equilibrium  is given by \(f_F^{\pm}(k)=[e^{(k\mp\mu)/T}+1]^{-1}\) with chemical potential $\mu$. 
Similarly, the bare gluon propagators are given by~\cite{Kapusta:1989tk,Bellac:2011kqa} 
\begin{align}
G_{R/A}(K)&=
 \frac{ 1}{K^2\pm i\,\mathrm{sgn}(k_0)\epsilon}\label{eq:SRA_gluon},\\
G_{S}(K)
  & = -2\pi i [1+2f_{B}(k_0)]\delta(K^2).\label{eq:SF_gluon}
\end{align}
where $f_{B}$ is the distribution function of gluons, which in thermal equilibrium is given by  \(f_B(k)=[e^{k/T}-1]^{-1}\).

For the computation of the static  potential, only the temporal component ( denoted as the superscript  ''00'') of the gluon self-energy tensor \(\Pi^{\mu\nu}\) is required.  
At one-loop order, the temporal component of retarded gluon self-energy for massless partons in an infinite QGP medium  can be expressed as~\cite{Du:2016wdx,Mrowczynski:2000ed}
 \begin{align}\label{eq:PiR00}
 \Pi_{R}^{00 }(Q)
 =&-ig^2
	\int\frac{d^4K}{(2\pi)^4}
(k_0p_0+\bm{k}\cdot\bm{p})\nonumber\\
&\times\bigg[N_f\left({\Delta}_S(K){\Delta}_R(P)+{\Delta}_A(K){\Delta}_S(P)\right)\nonumber\\
&+2N_c\left(\tilde{\Delta}_F(K)\tilde{\Delta}_R(P)+\tilde{\Delta}_A(K)\tilde{\Delta}_S(P)\right)\bigg].
\end{align}
Here,  $D_{R/A/S}(K)=\displaystyle{\not} K\Delta_{R/A/S}(K)$ and $G_{R/A/S}(K)=\widetilde{\Delta}_{R/A/S}(Q)$.  $Q =(K-P)= (q_0, \widetilde{\bm{q}})$ denotes the external four-momentum in the one-loop diagram and is a soft scale. \(N_f\) and \(N_c\) denote the numbers of light-quark flavors and colors, respectively.
The coupling satisfies \(g^2=4\pi\alpha_s\), with the expression of the one-loop running coupling constant\cite{Ayala:2018wux}
\begin{equation}\label{eq:6}
\begin{aligned}
\alpha_s(T)&=\frac{12\pi}
{(11N_c-2N_f)\ln[(2\pi T/\Lambda_{\overline{\mathrm{MS}}})^2]}.
\end{aligned}
\end{equation}
We take \(\Lambda_{\overline{\mathrm{MS}}}=0.176\,\mathrm{GeV}\) and use the renormalization scale \(2\pi T\) for both quarks and gluons~\cite{Bazavov:2012ka}.

Finite-size effects in QCD matter have been studied using various approaches, including the momentum discretization with (anti-)periodic boundary conditions~\cite{Kovacs:2023kbv},  an infrared momentum cutoff~\cite{Bhattacharyya:2015zka,Pal:2023aai}, modifications of the density of states through the multiple reflection expansion \cite{Grunfeld:2017dfu}, and modified statistical distributions \cite{Castano-Yepes:2022nap}.
In the present work, we incorporate finite-size effects into the HTL gluon self-energies by implementing a lower momentum cutoff $k_{\min}=\pi/L$ in the thermal loop integrals, where $L$ denotes the characteristic spatial size of the medium. Accordingly, the momentum integrals are modified as 
\begin{align}\label{eq:momentum_cutoff}
    \int \frac{d^4K}{(2\pi)^4}\to \int_{|\bm{k}|\geq\pi/L} \frac{d^4K}{(2\pi)^3}
\end{align}

Applying the cutoff prescription in Eq.~(\ref{eq:momentum_cutoff}) to Eq.~(\ref{eq:PiR00}) within the HTL approximation, we obtain 
\begin{equation}\label{eq:PiR002}
\begin{aligned}
\Pi^{00}_{R/A}(Q)=m_{D,R}^2\left[\frac{q_0}{2q}
\ln\frac{q_0+q\pm i\epsilon}{q_0-q\pm i\epsilon}-1\right].
\end{aligned}
\end{equation}
All finite-size corrections to the retarded gluon self-energy are encoded in the Debye screening mass  ($m_{D,R}$), given by 
\begin{equation}\label{eq:mDR}
\begin{aligned}
m_{D,R}^2(T,L)&=\frac{g^2}{\pi^2}\int_{\pi/L}^\infty dk\,k\\
&\quad\times\left[N_f\sum_{b=\pm}f_F^b(k)+2N_cf_B(k)\right],\\
&=\frac{g^2N_f}{\pi^2}[I_F^+(T,L)+I_F^-(T,L)]\nonumber\\
&+\frac{2g^2N_c}{\pi^2}I_B(T,L).
\end{aligned}
\end{equation}
Here, the defined 
functions are given by
\begin{equation}\label{eq:A1}
\begin{aligned}
I_F^{\pm}(T,L)
&=\frac{\pi T}{L}\ln[1+e^{-(\pi/L\mp\mu)/T}]\\
&\quad-T^2\operatorname{Li}_2[-e^{-(\pi/L\mp\mu)/T}],\\
I_B(T,L)
&=-\frac{\pi T}{L}\ln(1-e^{-\pi/(LT)})\\
&\quad+T^2\operatorname{Li}_2(e^{-\pi/(LT)}),
\end{aligned}
\end{equation}
where  $\operatorname{Li}_2$ denotes the polylogarithm  function.

The temporal component of the symmetric gluon self-energy is given by  
 \begin{align}\label{eq:PiS00}
	\Pi^{00}_{S}(Q)
 =&-i g^2
	\int\frac{d^4K}{(2\pi)^4}(k_0p_0+\bm{k}\cdot\bm{p})\nonumber\\
&\times\bigg[ N_f\bigg(\Delta_S(K)\Delta_S(P)\nonumber\\
&-(\Delta_R(K)-\Delta_A(K))(\Delta_R(P)-\Delta_A(P))\bigg)\nonumber\\
&+2N_c\bigg(\tilde{\Delta}_S(K)\tilde{\Delta}_S(P)\nonumber\\
&-\left(\tilde{\Delta}_R(K)-\tilde{\Delta}_A(K)\right)\left(\tilde{\Delta}_R(P)-\tilde{\Delta}_A(P)\right)\bigg)\bigg].
\end{align}
Using the relations  $\Delta_R(K)-\Delta_A(K)=\widetilde{\Delta}_R(K)-\widetilde{\Delta}_A(K)=-  2\pi i\delta(K^2)\mathrm{sgn}(k_0)$ and applying the HTL approximation, the symmetric gluon self-energy in a finite-size medium reduces to
\begin{equation}\label{eq:PiS002}
\begin{aligned}
\Pi_S^{00}(Q)=-\frac{2\pi iT}{q}m_{D,S}^2\Theta(q^2-q_0^2).
\end{aligned}
\end{equation}
The finite-size dependence in the symmetric gluon self-energy is encoded in the Landau damping mass scale ($m_{D,S}$), given by  
\begin{equation}\label{eq:mDS}
\begin{aligned}
m_{D,S}^2(T,L)&=\frac{g^2}{2\pi^2T}\int_{\pi/L}^\infty dk\,k^2\\
&\quad\times\Bigl[N_f\sum_{b=\pm}f_F^b(k)(1-f_F^b(k))\\
&\qquad+2N_cf_B(k)(1+f_B(k))\Bigr]\\
&=\frac{g^2N_f}{2\pi^2T}[J_F^+(T,L)+J_F^-(T,L)]\nonumber\\
&+\frac{g^2N_c}{\pi^2T}J_B(T,L),
\end{aligned}
\end{equation}
where the defined functions are written as
\begin{equation}\label{eq:A2}
\begin{aligned}
J_F^\pm(T,L)
&=T[\frac{\pi^2}{L^2}f_F^\pm(\pi/L)+2I_F^\pm(T,L)],\\
J_B(T,L)
&=T[\frac{\pi^2}{L^2}f_B(\pi/L)+2I_B(T,L)].
\end{aligned}
\end{equation}
In the infinite-size limit, $L\to \infty$, the  Debye screening and Landau damping mass scales coincide: 
\begin{equation}\label{eq:2}
\begin{aligned}
m_{D,R}^2&=m_{D,S}^2\\
&=g^2\left[\left(\frac{N_c}{3}+\frac{N_f}{6}\right)T^2
+\frac{N_f\mu^2}{2\pi^2}\right].
\end{aligned}
\end{equation}

\begin{figure*}[tbp]
\centering
\includegraphics[width=\linewidth]{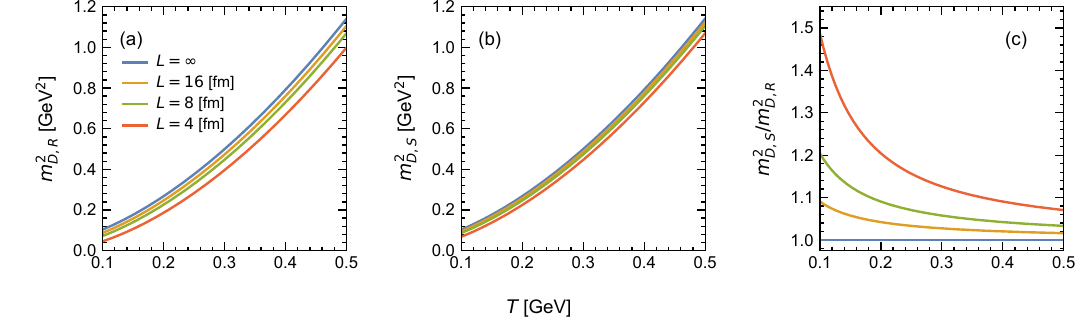}
\caption{Temperature dependence of the Debye screening mass squared $m_{D,R}^2$ (panel a),  Landau damping  mass squared $m_{D,S}^2$ (panel b), and  their ratio $\lambda=m_{D,S}^2/m_{D,R}^2$ (panel c) for different system sizes $L=\infty,16,8,4$ fm.}
\label{fig:debye}
\end{figure*}

Fig.~\ref{fig:debye} shows the squared Debye screening mass  \(m_{D,R}^2\),  squared Landau damping  mass scale \(m_{D,S}^2\), and their ratio \(m_{D,S}^2/m_{D,R}^2\) as functions of temperature at different medium sizes. Both masses increase with temperature, whereas finite-size effects suppress both masses as the system size \(L\) decreases. Compared to their infinite-size results,  $m_{D,R}^2$ exhibits a larger relative suppression than $m_{D,S}^2$, resulting in $m_{D,S}^2/m_{D,R}^2>1$. This difference becomes more pronounced as the system size decreases.

In Coulomb gauge, the temporal component of the retarded/advanced resummed gluon propagators ($G_{R/A}^{00*}$) is obtained from the Schwinger-Dyson equation
\begin{align}
G_{R/A}^{00*}(Q)&=G_{R/A}^{00}(Q)+G_{R/A}^{00}(Q)\Pi_{R/A}^{00}(Q)G_{R/A}^{00*}(Q)\nonumber\\
&=\frac{1}{q^2-m_{D,R}^2\left[\frac{q_0}{2q}
\ln\frac{q_0+q\pm i\epsilon}{q_0-q\pm i\epsilon}-1\right]}.\label{eq:GR00*_v1}
\end{align}
Here, the temporal component of the bare retarded/advanced gluon propagator satisfies \(G_R^{00}(Q)=G_A^{00}(Q)=1/q^2\).
Substituting Eq.~(\ref{eq:PiR002}) into the above equation and expanding to leading order in $q_0$, we obtain 
\begin{equation}\label{eq:GR00*_q0}
G_{R/A}^{00*}(Q)=\frac{1}{q^2+m_{D,R}^2}\mp \frac{ i q_0 \pi m_{D,R}^2}{2q(q^2+m_{D,R}^2)^2} +\mathcal{O}(q_0^2).
\end{equation}

The temporal component of the symmetric resummed propagator ($G_{S}^{00*}$) generally  is obtain from~\cite{Du:2016wdx,Carrington:1997htl}
\begin{align}\label{eq:GS00*_v1}
&{G}^{00*}_S(Q)=(1+2f_{B}(q_0))\mathrm{sgn}(q_0)({G}^{00*}_R(Q)-{G}^{00*}_A(Q))\nonumber\\
& +[{\Pi}^{00}_S(Q)-\left(1+2 f_{B}(q_0)\right)\mathrm{sgn}(q_0)\left({\Pi}^{00}_R(Q)-{\Pi}^{00}_A(Q)\right)]\nonumber\\
&\times{G}^{00*}_A(Q){G}^{00*}_R(Q).
\end{align}
Using the identity ${G}^{00*}_R(Q)-{G}^{00*}_A(Q)={G}^{00*}_A(Q){G}^{00*}_R(Q)\\\left({\Pi}^{00}_R(Q)-{\Pi}^{00}_A(Q)\right)$ and substituting Eq.~(\ref{eq:PiS002}) into Eq.~(\ref{eq:GS00*_v1}), in the low-frequency limit, we obtain
\begin{align}
G_S^{00*}(Q)&={G}^{00*}_R(Q)\Pi_{S}^{00}(Q){G}^{00*}_A(Q)\\
&=-\frac{2\pi iT\,m_{D,S}^2}{q(q^2+m_{D,R}^2)^2}+\mathcal{O}(q_0^2)\label{eq:GS00*_q0}.
\end{align}

\section{Complex heavy-quark potential in a finite-size medium}\label{sec:3}
As discussed in the Introduction, the Cornell potential consists of a perturbative Coulombic term and a nonperturbative confining term. 
Within the HTL framework, the medium modification of the perturbative Coulombic term is obtained from the HTL-resummed gluon propagators, which account for Debye screening and Landau damping.
However, the in-medium modification of the nonperturbative confining contribution has not yet been fully characterized, and several phenomenological approaches have been proposed. 
In the KMS model, a temperature-dependent screening mass is introduced into the Cornell potential to account for the medium screening of the string term~\cite{Karsch:1987pv}. In Ref.~~\cite{Thakur:2013nia}, the HTL dielectric permittivity is applied to the Cornell potential to incorporate medium modifications of both its real and imaginary parts.
In Refs.~\cite{Burnier:2015tda,Lafferty:2019jpr}, the medium-modified string contribution is obtained by solving the generalized Gauss-law equation with the HTL dielectric permittivity.
Alternatively, a dimension-two gluon condensate contribution is incorporated  into the HTL-resummed gluon propagator to  model nonperturbative contributions to the complex in-medium heavy-quark potential~\cite{Guo:2018vwy}.

In the present work, we extend the HTL dielectric permittivity approach of Ref.~\cite{Thakur:2013nia} to incorporate finite-size effects into the in-medium heavy-quark potential. The in-medium potential is then obtained by Fourier transforming the product of the  Cornell potential in momentum space and the inverse dielectric permittivity:
\begin{equation}\label{eq:Vexpression}
\begin{aligned}
V(\bm{r};T,L)&=\int\frac{d^3\bm{q}}{(2\pi)^{3/2}}
(e^{i\bm{q}\cdot\bm{r}}-1)\\
&\quad\times V_{\mathrm{Cornell}}(q)
\varepsilon^{-1}(q;T,L).
\end{aligned}
\end{equation}
Here, $\bm{r}$ denotes the relative separation between the heavy quark and antiquark. In the real-time formalism, the inverse dielectric permittivity is obtained from the static limit of the temporal component of the 11-component resummed gluon propagator:
\begin{equation}
\begin{aligned}
\varepsilon^{-1}(q;T,L)
&=q^2\lim_{q_0\to0}G_{11}^{00*}(Q)\\
&=\frac{q^2}{2}\lim_{q_0\to0}
\left[G_R^{00*}(Q)+G_A^{00*}(Q)+G_S^{00*}(Q)\right].
\end{aligned}
\end{equation}
Using Eqs.~(\ref{eq:GR00*_q0}) and (\ref{eq:GS00*_q0}), we obtain
\begin{equation}\label{eq:epsilon}
\begin{aligned}
\varepsilon^{-1}(q;T,L)
&=\frac{q^2}{q^2+m_{D,R}^2}
-i\frac{\pi Tq\,m_{D,S}^2}
{(q^2+m_{D,R}^2)^2}.
\end{aligned}
\end{equation}

We restrict finite-size corrections to the thermal medium response and neglect possible finite-size modifications of the vacuum heavy-quark potential. Accordingly, we adopt the standard Cornell potential as the vacuum input, which in momentum space is given by~\cite{Eichten:1978model,Agotiya:2008ie}
\begin{equation}\label{eq:Vcornell}
V_{\mathrm{Cornell}}(q)
=-\sqrt{\frac{2}{\pi}}\frac{C_F\alpha_s}{q^2}
-\frac{4\sigma}{\sqrt{2\pi}\,q^4}.
\end{equation}
Here, $C_F=(N_c^2-1)/(2N_c)$ and the string tension is fixed at $\sigma=(0.44\,\mathrm{GeV})^2$~\cite{Thakur:2020ifi}. Substituting Eqs.~(\ref{eq:epsilon}) and (\ref{eq:Vcornell}) into Eq.~(\ref{eq:Vexpression}), we obtain the real and imaginary parts of the in-medium heavy-quark potential:
\begin{align}
\mathrm{Re}\,V(r;T,L)
&=-C_F\alpha_s m_{D,R}
\left(\frac{e^{-\hat{r}}}{\hat{r}}+1\right)\nonumber\\
&\quad+\frac{2\sigma}{m_{D,R}}
\left(\frac{e^{-\hat{r}}-1}{\hat{r}}+1\right),
\label{eq:ReV}\\
\mathrm{Im}\,V(r;T,L)
&=-\lambda T\left[
C_F\alpha_s\phi_2(\hat{r})
+\frac{2\sigma}{m_{D,R}^2}\chi_2(\hat{r})
\right],
\label{eq:ImV}
\end{align}
where $\hat{r}=m_{D,R}r$, $\lambda=m_{D,S}^2/m_{D,R}^2$, and the dimensionless functions are defined as
\begin{equation}
\begin{aligned}
\phi_2(y)&=2\int_0^\infty dz\,\frac{z}{(1+z^2)^2}
\left[1-\frac{\sin(yz)}{yz}\right],\\
\chi_2(y)&=2\int_0^\infty dz\,\frac{1}{z(1+z^2)^2}
\left[1-\frac{\sin(yz)}{yz}\right].
\end{aligned}
\end{equation}

\begin{figure}[tbp]
\centering
\includegraphics[width=\linewidth]{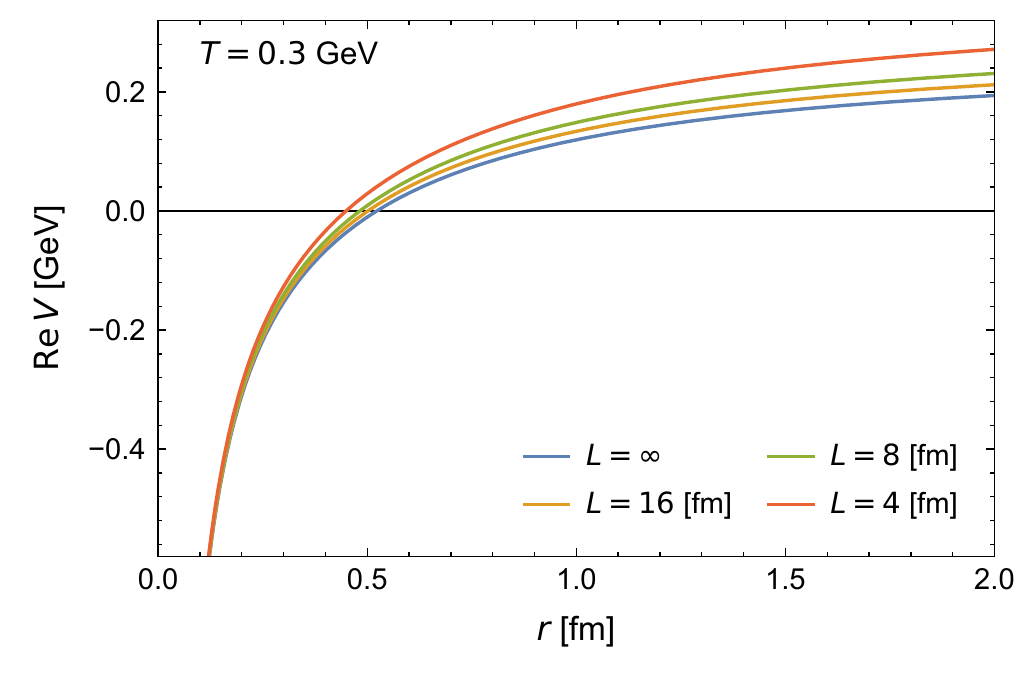}
\includegraphics[width=\linewidth]{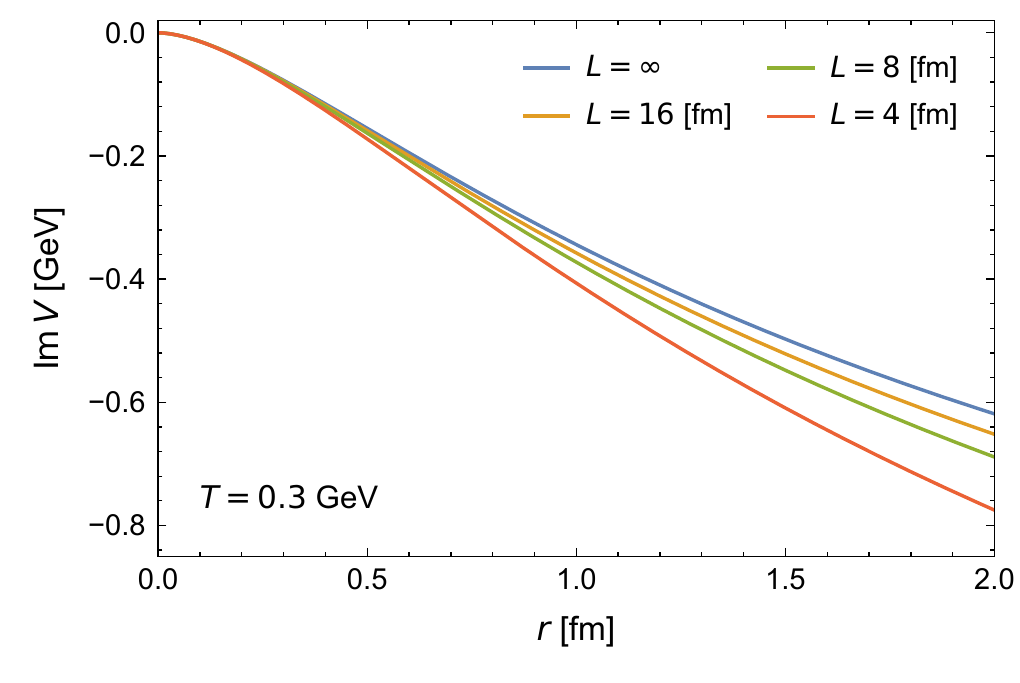}
\caption{Real (upper panel) and imaginary (lower panel) parts of the heavy-quark potential as functions of the quark-antiquark separation $r$ at $T=0.3$ GeV for different system sizes $L=\infty,16,8,$ and $4$ fm.} 
\label{fig:potential}
\end{figure}

Fig.~\ref{fig:potential} shows both the real and imaginary parts of the heavy-quark potential as a function of  quark-antiquark separation  $r$ at \(T=0.3\) GeV for different medium sizes.
In the upper panel of Fig.~\ref{fig:potential}, the real part of the potential,  $\mathrm{Re}\,V$ increases with the quark-antiquark separation and gradually approaches a plateau at large distances. As the system size $L$ increases, the potential approaches the plateau more rapidly, reflecting stronger Debye screening associated with a larger $m_{D,R}$. Conversely, reducing $L$ suppresses $m_{D,R}$ and weakens the screening effect.
In the lower panel, the magnitude of the imaginary part of the potential, $|\mathrm{Im}\,V|$, increases with $r$ and becomes larger as $L$ decreases. This behavior results from the competition among $\lambda$, $m_{D,R}$, and the integral functions $\phi_2(\hat r)$ and $\chi_2(\hat r)$. As $L$ decreases, $\lambda$ increases as shown in Fig.~\ref{fig:debye} (c), whereas $\hat r=m_{D,R}r$ decreases, leading to smaller values of the integral functions. Meanwhile, the explicit $m_{D,R}^{-2}$ factor in the string contribution also enhances the magnitude of the imaginary potential. The combined effect leads to the overall enhancement of $|\mathrm{Im}\,V|$.

\section{Quarkonium dissociation in the finite-size system}\label{sec:4}

\subsection{ Schr\"odinger  equation with the full complex potential}\label{sec:4.1}
Having obtained the finite-size modified complex heavy-quark potential, we proceed to solve the Schr\"odinger equation to determine the properties of heavy quarkonia. In Refs.~\cite{Srivastava:2018vxp,Thakur:2020ifi,Agotiya:2016bqr,Nilima:2026udw}, the Schr\"odinger equation was solved using only the real part of the potential, while the thermal width was estimated by treating the imaginary part as a perturbation. In contrast, we solve the Schr\"odinger equation with the full complex potential, obtaining the binding energies and thermal widths directly from the complex eigenenergies. Furthermore, unlike Ref.~\cite{Cheng:2019xlx}, which imposes hard-wall boundary conditions in an impenetrable spherical cavity, we introduce finite-size effects through the in-medium potential without imposing such boundaries on the quarkonium wave functions. Accordingly, the  radial Schr\"odinger equation  is given by
\begin{equation}\label{eq:Schrodinger_equation}
\begin{aligned}
&\Bigl[-\frac{1}{m_Q}\frac{d^2}{dr^2}+\frac{l(l+1)}{m_Q r^2}
+U_{}(r;T,L)\Bigr]u_{nl}(r)\\
&\qquad=\mathcal E_{nl}u_{nl}(r).
\end{aligned}
\end{equation}
Here, $u_{nl}(r)$ is the reduced radial wave function, related to the radial wave function by $R_{nl}(r)=u_{nl}(r)/r$, and $\mathcal{E}_{nl}$ is the corresponding complex eigenenergy. We focus on the $1S$ ground states of charmonium and bottomonium, namely, $J/\psi$ and $\Upsilon(1S)$, corresponding to $n=1$ and $l=0$, and the centrifugal term vanishes. Their reduced radial wave functions and complex eigenenergies are denoted by $u_{1S}\equiv u_{10}$ and $\mathcal{E}_{1S}\equiv\mathcal{E}_{10}$, respectively. The regularity condition at the origin requires $u_{1S}(0)=0$. The heavy-quark masses are taken as $m_c=1.25 \mathrm{GeV}$ for $J/\psi$ and $m_b=4.66 \mathrm{GeV}$ for $\Upsilon(1S)$.

We define the effective potential $U$ for the Schr\"odinger equation by subtracting the asymptotic value of the real part of $V$, while retaining its imaginary part:
\begin{equation}\label{eq:19}
\begin{aligned}
\mathrm{Re}\,U(r;T,L)
&=\mathrm{Re}\,V(r;T,L)-\mathrm{Re}\,V(\infty;T,L)\\
&=-C_F\alpha_sm_{D,R}\frac{e^{-\hat{r}}}{\hat{r}}\\
&\quad+\frac{2\sigma}{m_{D,R}}
\frac{e^{-\hat{r}}-1}{\hat{r}},\\
\mathrm{Im}\,U(r;T,L)
&=\mathrm{Im}\,V(r;T,L).
\end{aligned}
\end{equation}
This choice sets the real part of the potential at infinite separation to zero, while preserving the imaginary part that physically describes the in-medium damping of heavy quarkonia~\cite{Margotta:2011ta}.

We numerically solve the radial  Schr\"odinger equation using the finite-difference method. The radial interval $[0,r_{\max}]$ is divided into $N$ equal intervals, with grid points $r_j=jh$ ($j=0,\ldots,N$) and spacing $h=r_{\max}/N$. We impose $u_{1S}(r_{\max})=0$ to approximate the vanishing of the bound-state wave function at large distances. The numerical results are converged for $h\leq0.025 \mathrm{GeV}^{-1}$ and $r_{\max}\geq60 \mathrm{GeV}^{-1}$.

Using the three-point central difference approximation for the second radial derivative~\cite{GUARDIOLA1982374,TRUHLAR1972123}, Eq.~(\ref{eq:Schrodinger_equation}) is converted into a matrix eigenvalue equation:
\begin{equation}
H\bm{u}=\mathcal{E}_{1S}\bm{u},
\qquad
\bm{u}=(u_{1S}(r_1),\ldots,u_{1S}(r_{N-1}))^T.
\end{equation}
Here, $\bm{u}$ contains the reduced radial wave function at interior grid points, and $H$ is an $(N-1)\times (N-1)$ tridiagonal matrix has the following nonzero elements:
\begin{equation}\label{eq:21}
\begin{aligned}
H_{jj}&=\frac{2}{m_Qh^2}+U_{}(r_j;T,L),~j=1,\dots,N-1,\\
H_{j,j+1}&=H_{j+1,j}=-\frac{1}{m_Qh^2},~j=1,\dots,N-2.
\end{aligned}
\end{equation}
Since the eigenvalues are complex, ordering them by their real parts alone may not reliably identify the $1S$ state. 
We therefore introduce an auxiliary parameter $\eta$ to gradually incorporate the imaginary part of the potential:
\begin{equation}\label{eq:22}
\begin{aligned}
H(\eta)&=\mathrm{Re}\, H+i\eta\operatorname{diag}(\mathrm{Im}\,U),\\
&\qquad 0\le\eta\le1.
\end{aligned}
\end{equation}
 For each $T$ and $L$, we first solve $H(0)=\mathrm{Re}\,H$ to obtain the ground-state eigenpair $(\mathcal{E}^{(0)}_{1S},\bm{u}_{1S}^{(0)})$. We then gradually increase $\eta$ from 0 to 1, using the eigenvector obtained at each step as the initial guess for the next step. At each step, we select the eigenstate whose eigenvector has the largest overlap with that from the preceding step, thereby tracking the same state throughout the process.  Finally, at $\eta=1$, we obtain the complex eigenenergy $\mathcal{E}_{1S}(T,L)$ and the corresponding reduced radial wave function $u_{1S}(r;T,L)$ for the full complex potential.

\begin{figure}[htbp]
\centering
\includegraphics[width=\linewidth]{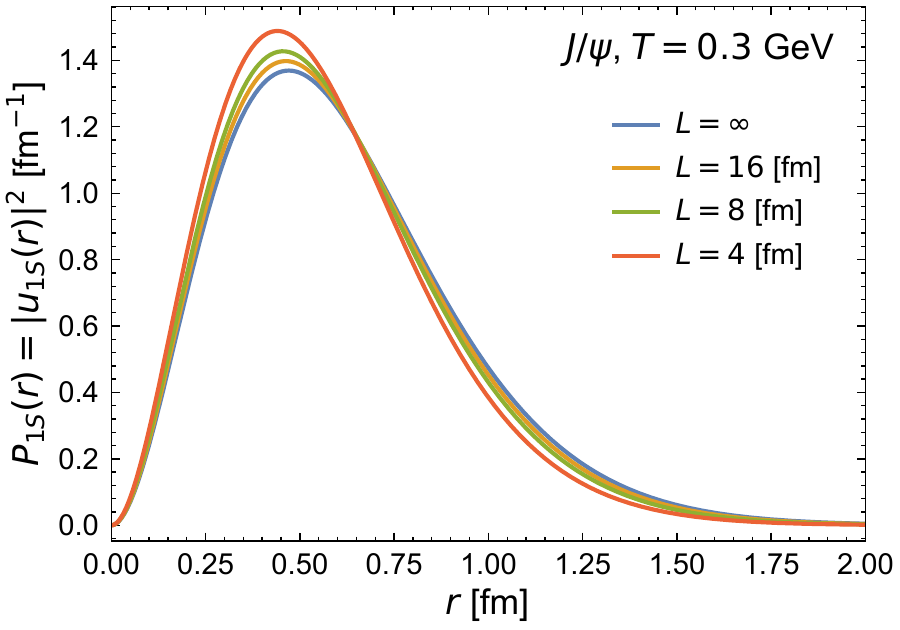}
\includegraphics[width=\linewidth]{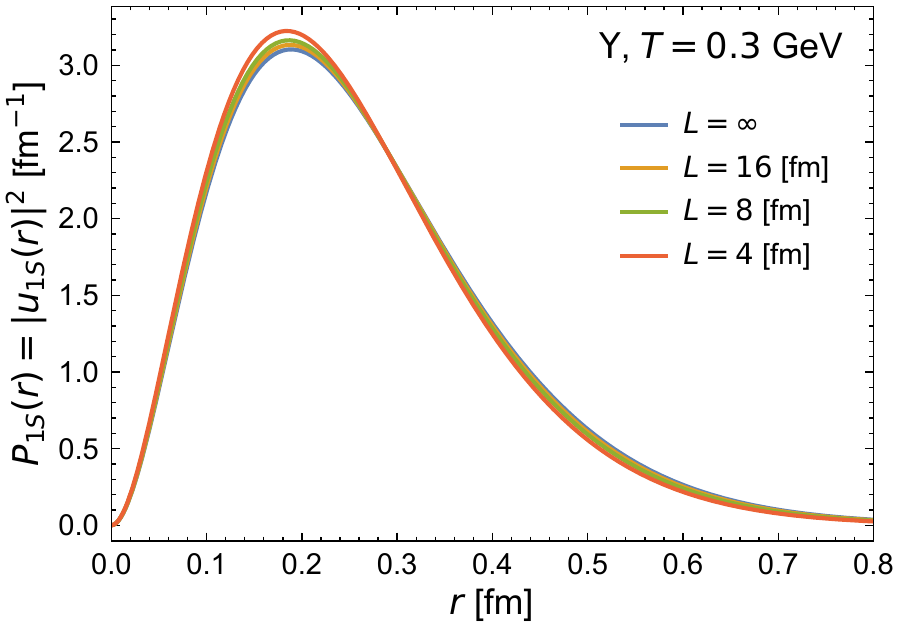}
\caption{Radial probability densities $P_{1S}$ of charmonium $J/\psi$ (upper panel) and bottomonium $\Upsilon$ (lower panel) as functions of the quark-antiquark separation $r$ at $T=0.3$ GeV for different system sizes.
}
\label{fig:wave_functions}
\end{figure}
Fig.~\ref{fig:wave_functions} shows the radial probability densities of $J/\psi$ and $\Upsilon$ at $T=0.3$ GeV for different system sizes. As the system size decreases, both probability distributions become more localized, with higher peaks and reduced long-distance tails. This behavior is more pronounced for $J/\psi$, whereas the radial probability density of $\Upsilon$ remains nearly unchanged. This difference is consistent with the more extended spatial distribution of $J/\psi$, which makes it more sensitive to the finite-size effects than the more compact $\Upsilon$.

\subsection{Binding energy, thermal width, and dissociation temperature}\label{sec:4.2}
The binding energy $E_{\mathrm{bind}}$ and thermal width $\Gamma$ of the $1S$ quarkonium state are directly determined from its complex eigenenergy $\mathcal{E}_{1S}=\mathrm{Re}\,\mathcal{E}_{1S}-i\Gamma/2$ as
\begin{equation}\label{eq:24}
\begin{aligned}
E_{\mathrm{bind}}&=-\mathrm{Re}\,\mathcal{E}_{1S},\\
\Gamma&=-2\mathrm{Im}\,\mathcal{E}_{1S}.
\end{aligned}
\end{equation}
The dissociation temperature $T_{\mathrm d}$ is estimated using the criterion that the thermal width equals twice the binding energy~\cite{Thakur:2013nia,Solanki:2024ayy,Srivastava:2018vxp}:
\begin{equation}\label{eq:26}
2E_{\mathrm{bind}}(T_{\mathrm d},L)=\Gamma(T_{\mathrm d},L).
\end{equation}

\begin{figure}[htbp]
\centering
\includegraphics[width=\linewidth]{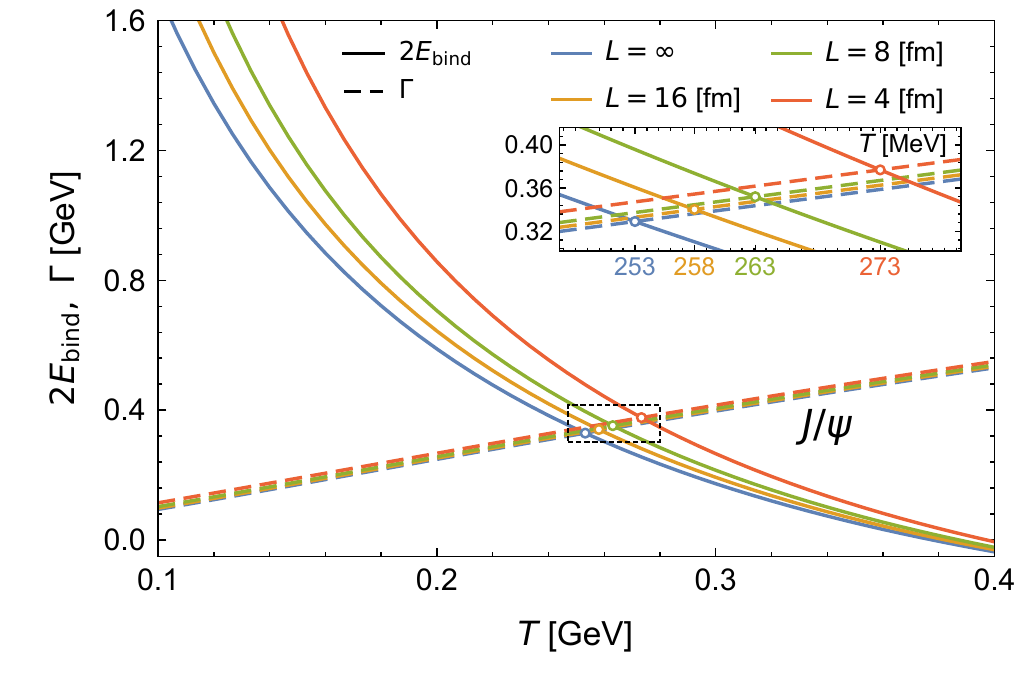}
\includegraphics[width=\linewidth]{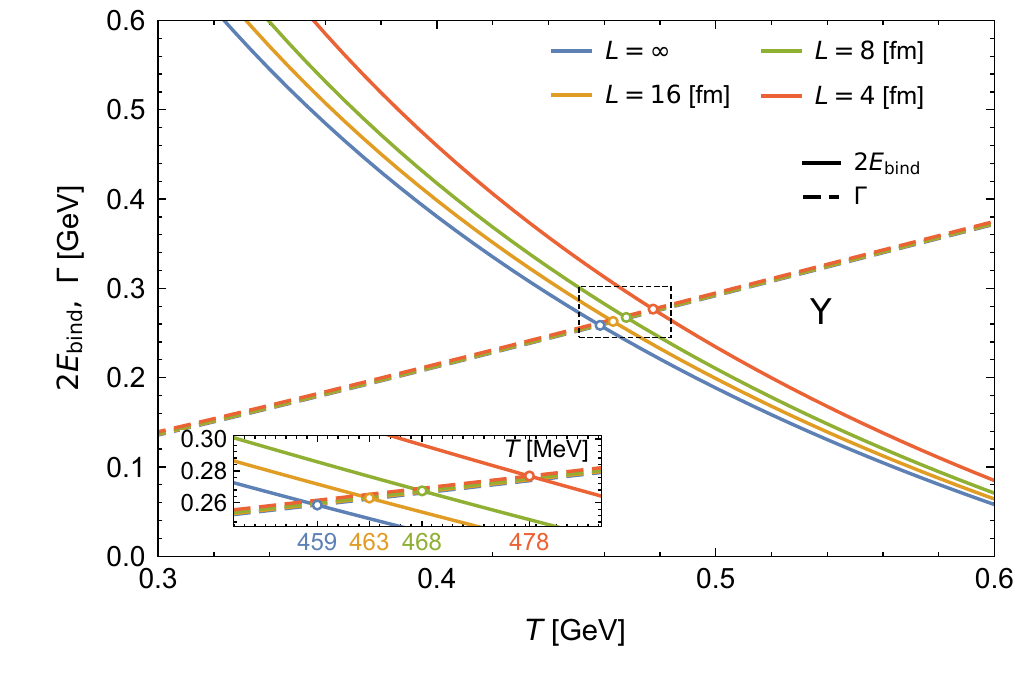}
\caption{Twice the binding energies (solid curves), thermal widths (dashed curves), and dissociation temperatures (open circles) for $J/\psi$ (upper panel) and $\Upsilon$ (lower panel) as functions of temperature for different system sizes. The insets show enlarged views of the regions around the dissociation temperatures.}
\label{fig:melting_T}
\end{figure}
Fig.~\ref{fig:melting_T} shows the temperature dependence of twice the binding energies and thermal widths of $J/\Psi$ (upper panel) and $\Upsilon$ (lower panel) for different system sizes.  
As the temperature increases, the binding energies of both states decrease, while  their thermal widths increase, indicating progressively weaker binding and stronger thermal damping. At a fixed temperature, reducing the system size $L$ leads to a noticeable increase in the binding energies, whereas the thermal widths exhibit only a slight increase. 
The weak dependence of the thermal width on system size can be understood from the imaginary potential weighted by the quarkonium probability density. As the system size decreases, the magnitude of the imaginary potential increases, while the wave function becomes more localized, reducing the contribution from larger separations where thermal damping is stronger. These competing effects can partially compensate for each other, resulting in a relatively small change in the thermal width. We have also examined the dependence of our results on the heavy-quark potential model by employing an alternative complex potential based on the dimension-two gluon condensate~\cite{Guo:2018vwy}. The binding energies and thermal widths exhibit the same qualitative finite-size dependence, indicating that our findings are not sensitive to the specific treatment of the nonperturbative potential.
 Since the enhancement of $2E_{\mathrm{bind}}$ dominates over that of $\Gamma$ near the dissociation point, the dissociation temperatures increase as the system size decreases, as indicated by the open circles in Fig.~\ref{fig:melting_T}.
The corresponding values are summarized in Table~\ref{tab:1}. 
At $L=4$ fm, the melting temperatures are higher than their corresponding values in the infinite-system limit by 
8.0\% for $J/\psi$ and 4.1\% for $\Upsilon$, indicating that the finite-size effect is more pronounced for $J/\psi$ than for $\Upsilon$. 

The finite-size dependence of the dissociation temperatures obtained in this work is opposite to that reported in Ref.~\cite{Cheng:2019xlx}. In that study, finite-size effects were introduced through hard-wall boundary conditions on the two-body wave function in an impenetrable spherical cavity, while the in-medium potential remained independent of the cavity radius. In contrast, we incorporate finite-size effects into the HTL gluon self-energies through an infrared momentum cutoff, yielding a size-dependent complex potential that accounts for both Debye screening and Landau damping. The dissociation criteria also differ: a real effective potential and the condition $E_{\mathrm{bind}}=0$ were employed in Ref.~\cite{Cheng:2019xlx}, whereas we adopt $2E_{\mathrm{bind}}=\Gamma$. Nevertheless, we have verified that our predicted increase in dissociation temperatures with decreasing system size persists when the criterion $E_{\mathrm{bind}}=0$ is adopted.

\begin{table}[htbp]
\centering
\caption{Dissociation temperatures for $J/\psi$ and $\Upsilon$ obtained with the criterion $2E_{\mathrm{bind}}=\Gamma$, and their shifts relative to the infinite medium values.}
\label{tab:1}
\small
\setlength{\tabcolsep}{4pt}
\renewcommand{\arraystretch}{1.18}
\begin{tabular}{rcccc}
\toprule
$L$ & \shortstack{$T_{\mathrm d}(J/\psi)$\\{}[MeV]} & \shortstack{$\Delta T_{\mathrm d}(J/\psi)$\\{}[MeV]} & \shortstack{$T_{\mathrm d}(\Upsilon)$\\{}[MeV]} & \shortstack{$\Delta T_{\mathrm d}(\Upsilon)$\\{}[MeV]} \\
\hline
$\infty$ & 253.20 & 0.00 & 458.53 & 0.00 \\
16 fm & 258.09 & 4.89 & 463.19 & 4.66 \\
8 fm & 263.08 & 9.88 & 467.92 & 9.39 \\
4 fm & 273.36 & 20.16 & 477.55 & 19.02\\ 
\toprule
\end{tabular}
\end{table}

\section{Conclusions}\label{sec:5}

In this work, we have investigated the finite-size effects of the QGP on the complex heavy-quark potential and heavy quarkonium dissociation.
By implementing an infrared momentum 
cutoff  into the thermal loop integrals,
we  calculate  the finite-size modified HTL gluon self-energies in the real-time formalism. 
The resulting self-energies are used to construct the resummed gluon propagators and the corresponding dielectric permittivity, from which the complex heavy-quark potential is obtained.
We find that the finite-size effects modify both Debye screening and Landau damping. In particular, the Landau damping mass scale remains larger than the Debye screening mass, and their difference becomes more pronounced as the system size decreases. Consequently, reducing the system size weakens color screening, shifting the real part of the potential upward, while enhancing the magnitude of its imaginary part.

By solving the  Schr\"odinger equation with the finite-size modified complex potential,  we obtain the binding energies and thermal widths of $J/\psi$ and $\Upsilon$ from their complex eigenenergies.  Although both the binding energies and thermal widths  increase as the system size decreases, the stronger enhancement of binding leads to higher dissociation temperatures for quarkonium states, indicating that finite-size modifications of the medium response can enhance the stability of heavy quarkonia in smaller QGP systems. 

In future work, it would be interesting to incorporate both finite-size modifications of the QGP medium response and the spatial confinement of quarkonium states into a unified framework. 
A consistent treatment of both effects would provide further insight into the interplay between medium modifications and geometric confinement in heavy quarkonium dissociation.

\section*{Acknowledgments}
This work is supported by the National Natural Science Foundation of China under Grant No. 12605227 and  the Talent Scientific Start-up Foundation of Quanzhou Normal University.

\bibliography{references}
\end{document}